\documentclass[11pt, a4paper]{article}
\usepackage[a4paper, margin=2.5cm]{geometry}
\usepackage[T1]{fontenc}
\usepackage[english]{babel}
\usepackage{amsmath}
\usepackage{graphicx}
\usepackage{hyperref}

\title{No Action at a Distance in Everettian Quantum Mechanics: A Reply to Norsen}
\author{Lev Vaidman\\
\small School of Physics and Astronomy, Tel Aviv University, Tel Aviv 69978, Israel}
\date{}

\begin{document}

\maketitle

\begin{abstract}
In \emph{Snakes on a Hyper-Plane: Dynamical and Ontological Locality in Everettian Quantum Mechanics} (2026), Travis Norsen argues that an analysis of non-local ``beables'' (such as joint reduced density matrices across space-like separated regions) introduces ambiguity which questions the compatibility of the Many-Worlds Interpretation with relativistic causality. He presents his analysis in the framework I introduced in my recent paper \emph{The Many-Worlds Interpretation of Quantum Mechanics is the Only Way to Avoid Action at a Distance}. I argue that my framework does not lead to any ambiguity.
\end{abstract}

\begin{figure}[htbp]
    \centerline{\includegraphics[width=0.9\textwidth]{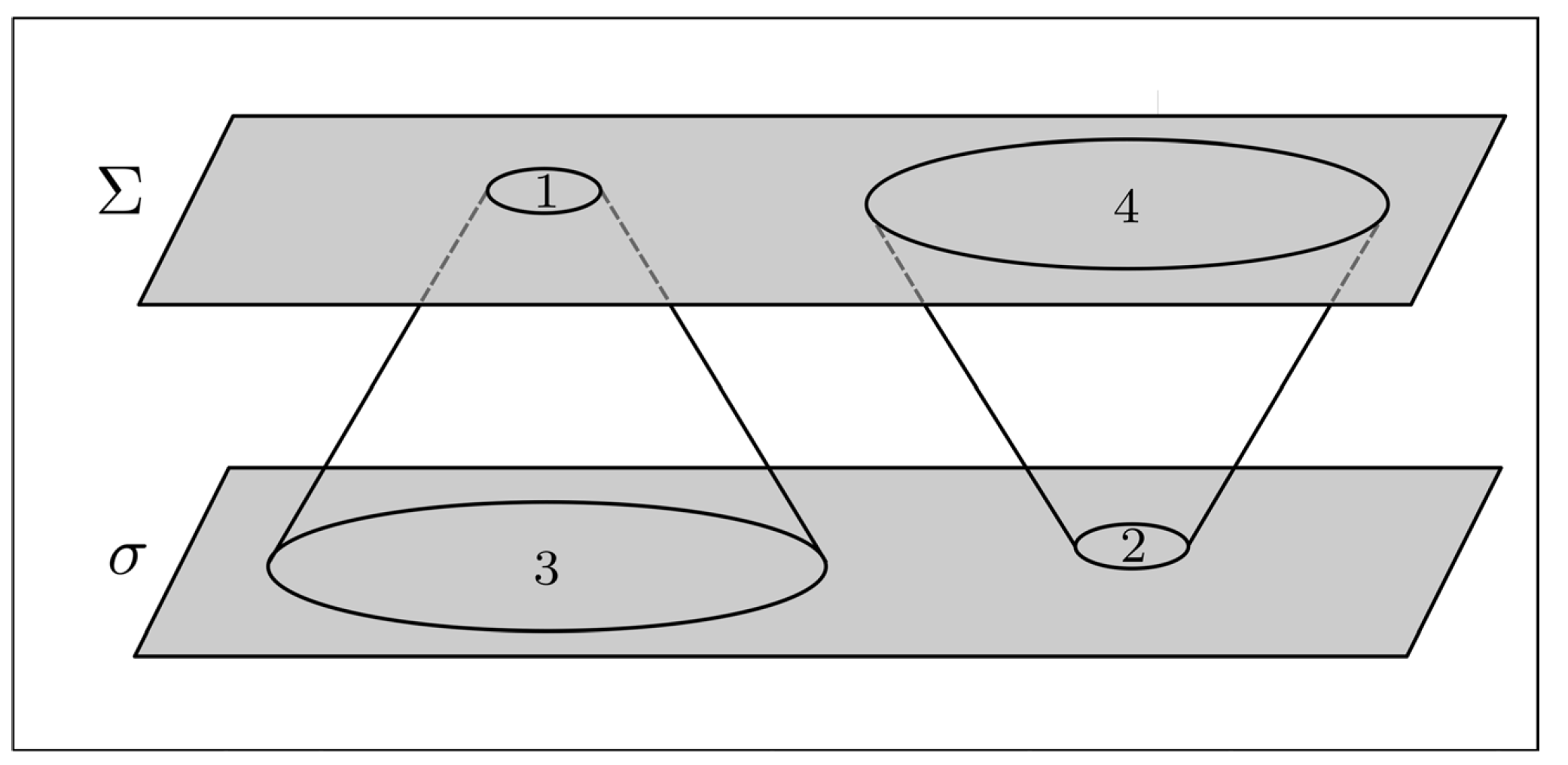}}
    \caption{Reproduction of Norsen's Fig.~4 \cite{norsen2026}: Diagram for the several formulations of dynamical locality. $\sigma$ and $\Sigma$ are, respectively, earlier and later space-like hyperplanes. $3$ is the intersection of the past light cone of $1$ with $\sigma$, while $4$ is the intersection of the future light cone of $2$ with $\Sigma$. $3$ and $2$ are non-overlapping, so $2$ is at space-like separation from $1$. According to Bell's formulation of dynamical locality: ``Full specification of what happens in $3$ makes events in $2$ irrelevant for predictions about $1$ in a locally causal theory.''}
    \label{fig:norsen4}
\end{figure}

\begin{figure}[htbp]
    \centerline{\includegraphics[width=0.9\textwidth]{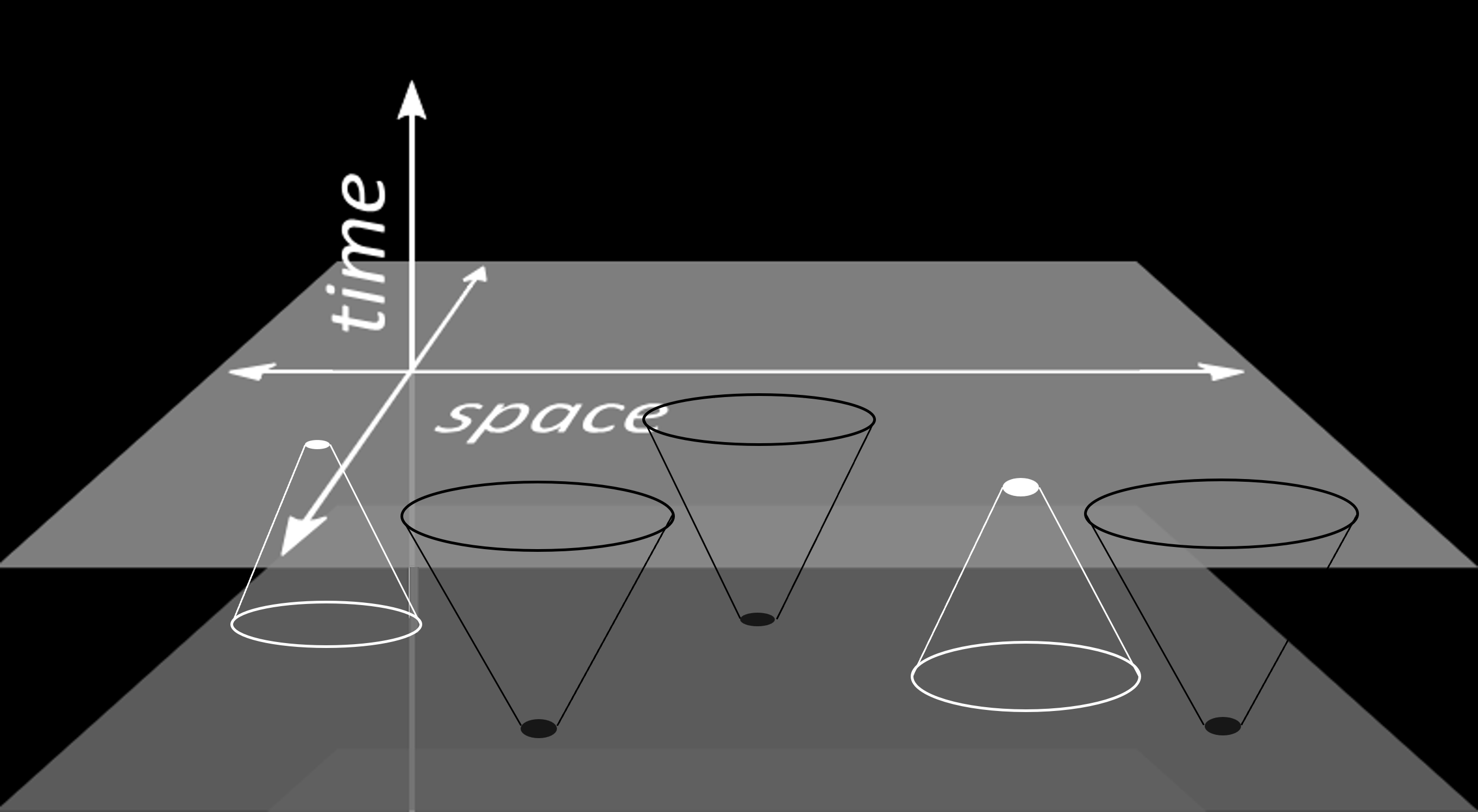}}
    \caption{\textbf{Action at a distance principle.} Reproduction of Fig.~1 from \cite{vaidman2026}. We consider universes which at the initial time have the identical descriptions everywhere except for \emph{action regions} described in black. At later time these universes will have identical descriptions everywhere spacelike separated from the action regions. Conversely, descriptions at a later time in effect regions (white) are fully specified by descriptions in their backward light cones.}
    \label{fig:vaidman1}
\end{figure}

In a recent paper \cite{norsen2026}, Travis Norsen writes that ``[w]e have a violation of the `strict' reading of Vaidman's `forward' (F) version of dynamical locality,'' questioning the absence of action at a distance in the Many-Worlds Interpretation (MWI) of quantum mechanics.
Norsen adopts my setup for formulating dynamical locality \cite{vaidman2026}, depicted in his Fig.~4 (reproduced here as Fig.~\ref{fig:norsen4}), which is the parallel of my Fig.~1 (reproduced here as Fig.~\ref{fig:vaidman1}). Whereas I discuss actions and effects in terms of differences in local features of the universal quantum state in specific spacetime regions, Norsen considers ``beables''---metaphysical entities defined as corresponding to something ``real'' in those locations. In his concrete examples, however, these beables are reduced density matrices (RDMs), the very same mathematical objects used in my analysis.

\begin{figure}[htbp]
    \centerline{\includegraphics[width=0.9\textwidth]{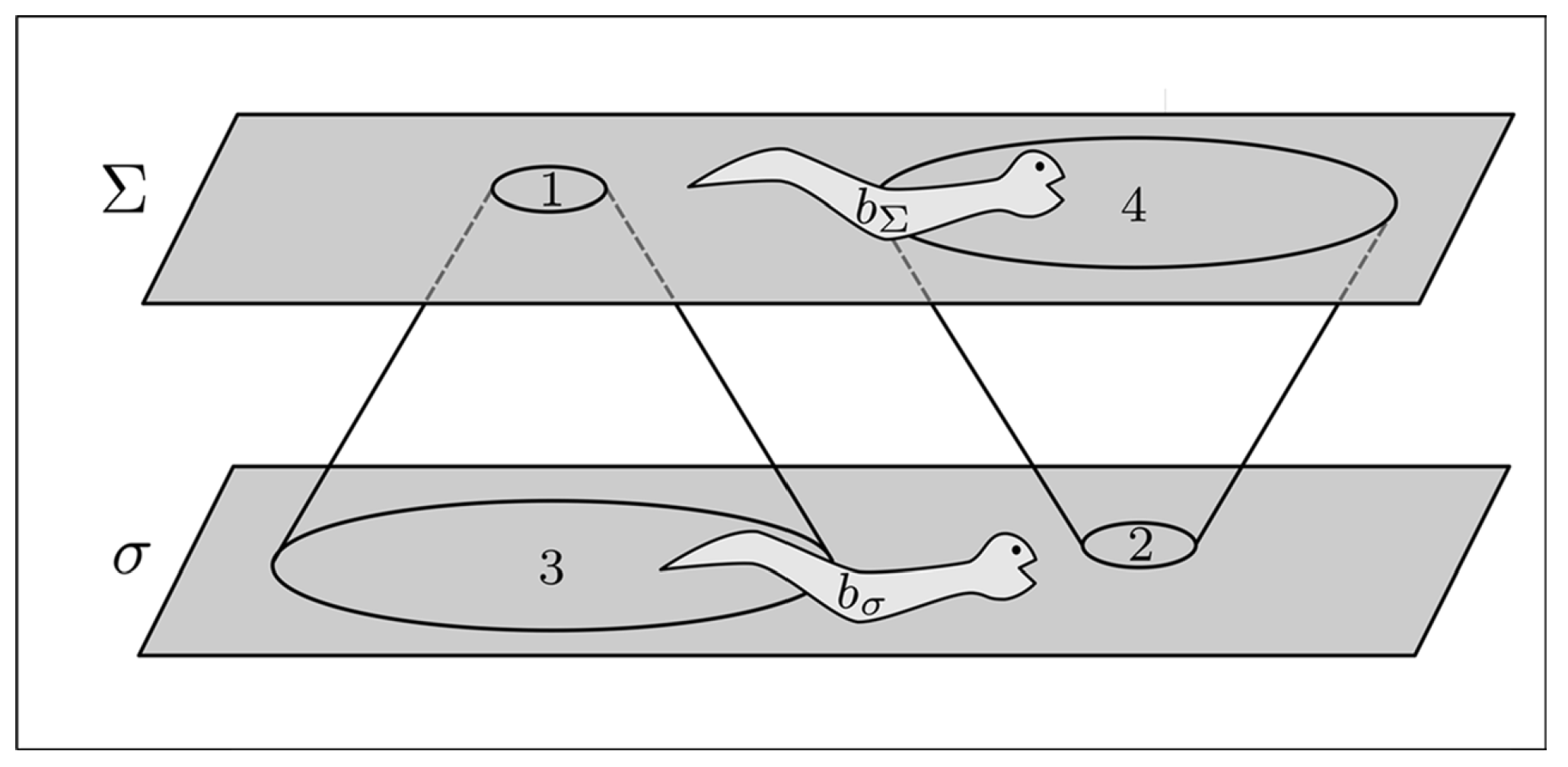}}
    \caption{Reproduction of Norsen's Fig.~5 \cite{norsen2026}: In a theory with snake-shaped non-local beables, our earlier (tacitly TELB-based) formulations of locality become ambiguous. For example: Is a snake-shaped non-local beable such as $b_\Sigma$ (that is partly inside of, but also partly outside of, the future light cone of region $2$) allowed to be among the effects of causes in $2$? Is $b_\sigma$ (partly inside of, but also partly outside of, the past light cone of region $1$) allowed to be among the causes of effects in $1$?}
    \label{fig:norsen5}
\end{figure}

Norsen argues that the standard approach tacitly assumes that all beables are local (a Theory of Exclusively Local Beables, or TELB), and that considering non-local beables leads to ambiguity which raises difficulties for understanding dynamical locality in the Everett interpretation. Introducing snake-shaped non-local beables in his Fig.~5 (reproduced here as Fig.~\ref{fig:norsen5}), he writes:
\begin{quote}
``But non-local (e.g., snake-shaped) beables can by definition span the boundary between $3$ and $\bar{3}$ or between $4$ and $\bar{4}$, and hence render our previous formulations of dynamical locality ambiguous.'' \cite{norsen2026}
\end{quote}
Note that in Norsen's examples, instead of a continuous, simply connected snake, we have a composite system across two separated regions $A$ and $B$, which is better described as a disconnected \emph{two-part beast}. Different beasts are described by different non-local beables---namely, joint RDMs $\rho_{AB}$---under the condition that the local RDMs $\rho_A$ and $\rho_B$ of the individual parts are unchanged.

In this Comment, I want to correct Norsen's claim that my framework is ambiguous for non-local properties. My framework, read together with its explicit prohibition of ``jamming'', already settles the ambiguity Norsen identifies.
Although I did not use the term ``non-local beables'', the framework of \cite{vaidman2026} was formulated for quantum states with non-local properties from the outset. I wrote that the stuff ``might have nonlocal properties (description of which requires reference to several locations), such as entanglement'', and that ``the description of stuff has local properties (which describe every local region), as well as nonlocal properties describing pairs of points (like EPR correlations), triplets of points (like GHZ correlations), etc.'' I also stated explicitly how such properties enter the locality condition: ``In addition to this requirement, I do not allow `jamming' \ldots\ i.e., changing correlations between disjoint regions that are spacelike separated from the action region.''
The prohibition is restricted to correlations between regions that are all spacelike separated from the action region; correlations involving a region inside the future light cone, such as Norsen's $b_\Sigma$, are allowed to change. On the cause side, \cite{vaidman2026} considers ``arbitrary differences in separate action regions'' and notes that it thereby ``implicitly allow[s] nonlocal (and thus nonphysical) actions'', so non-local properties as causes are also within its scope.

To address the supposed ambiguity for his non-local beables, Norsen introduces two labels: a ``permissive'' view and a ``strict'' view. On Norsen's permissive reading, a local intervention may alter a non-local beable if part of that non-local beable lies inside the future light cone of the intervention, and varying a non-local beable may affect a future local beable even if its past light cone only partially overlaps with the non-local beable. On Norsen's strict reading, a non-local beable cannot be affected by a past local intervention unless it lies \emph{entirely} inside the future light cone of the intervention, and a non-local beable can affect a future local beable only if it lies \emph{entirely} inside the past light cone of that local beable.

Let us apply my action at a distance principle (Fig.~\ref{fig:vaidman1}). In Norsen's scenario, the action region is $2$ (Fig.~\ref{fig:norsen5}). He asks about the effect on the snake $b_\Sigma$. The tail of the snake lies outside the future light cone of $2$, so its description must be the same for all states of $2$. In the figure, part of the snake is inside, so my locality principle does not enforce the description of the snake to remain unchanged. This corresponds to what Norsen calls the ``permissive reading.''

Locality forbids changing what is at a distance. After an action in $2$, the description of every region spacelike to $2$, and of every collection of such regions together with all correlations among them, is unchanged. That is the complete physical content of what lies outside the future light cone. The change of $b_\Sigma$ is a change of a joint property of two parts, one of which lies inside the future light cone of $2$. It makes no difference to any measurements, or correlations between measurements, performed outside that light cone. It can be revealed only by combining information from both parts, which can happen only inside the future light cone of $2$. In \cite{vaidman2026} I defined action at a distance as ``a local action that causes a change in a local property at a spacelike remote location''. Here no such property changes and, as the prohibition of jamming requires, neither do correlations between such locations.

Now consider $b_\sigma$ as a candidate cause of events in $1$.
The reverse form of my principle states that the description of the effect region $1$ is fully specified by the description of region $3$. Thus, if the description of the tail of the snake residing inside $3$ is the same across different non-local beables of the snake, region $1$ cannot be affected by varying the non-local beables of the snake. This is what Norsen calls the ``strict'' reading.

My framework provides an unambiguous dynamical locality principle for Everett's quantum mechanics---without requiring Norsen's ``permissive'' or ``strict'' labels. Curiously, Norsen mentions this fixed ``hybrid'' option (permissive about effects in the future but strict about causes in the past) but finds it less attractive.
This combination is not a hybrid of two choices but one rule: the description of any region, connected or not, is fixed by the description of its backward light cone.
This also blocks Norsen's argument for the strict view: suppose that an action in region $2$ changes a snake such as $b_\Sigma$, which in turn changes a local event spacelike separated from $2$. By the reverse form of my principle, that event is fully specified by the description of its backward light cone, which lies entirely outside the future light cone of $2$ and therefore, including all correlations within it, is unchanged; the non-local properties of the snake linking it to the inside of the light cone do not enter, so the chain cannot be completed. Moreover, the strict reading erases the distinction between non-separability and action at a distance: a local operation $\sigma_z$ on one particle of a singlet changes $\rho_{AB}$ while leaving $\rho_A$ and $\rho_B$ unchanged, so any quantum theory that includes the joint state of entangled systems in its ontology would be declared dynamically non-local, even without any measurement.

I want to mention that although I have used the language of beables above to engage with Norsen's paper, I do not find beables helpful in MWI. The RDMs under discussion supervene on the universal wave function. Taking the universal wave function as the ontology requires no additional local or non-local beables, and formulating actions and effects directly in terms of features of the quantum state in spacetime regions avoids introducing redundant ontological entities.
Norsen's argument that $\rho_{AB}$ is irreducible to $\rho_A$ and $\rho_B$ presupposes that the local RDMs form the fundamental base. On my view the base is the wave function, $\rho_{AB}$ is no more mysterious than $\rho_A$. Norsen objects that the universal state alone leaves no space-time ontology in which to discuss locality. However, in my framework three-dimensional space is given \cite{vaidman2026}, and the RDMs describe features of the wave function in regions of this space. This is all that is needed to formulate locality. The only question relevant to locality is whether the description of anything entirely spacelike to the action changes. It does not.

This work has been supported in part by the Israel Science Foundation Grant No.~1713/24 and the Alexander von Humboldt Foundation.

\paragraph{Data availability} No datasets were generated or analysed in this study.

\paragraph{Competing interests} The author declares no competing interests.


\begin{thebibliography}{9}

\bibitem{norsen2026}
T.~Norsen, ``Snakes on a Hyper-Plane: Dynamical and Ontological Locality in Everettian Quantum Mechanics,'' \emph{Foundations of Physics} \textbf{56}, 50 (2026).

\bibitem{vaidman2026}
L.~Vaidman, ``The Many-Worlds Interpretation of Quantum Mechanics is the Only Way to Avoid Action at a Distance,'' in \emph{Local Quantum Mechanics: Everett, Many Worlds, and Reality}, A.~Ney (ed.), (Oxford University Press 2026), pp. 61--81.

\end{thebibliography}
\end{document}